# Registry-selective reconstruction and localized moiré states in twisted bilayer $PtSe_2$

Zeyu Liu[1,2†], Zhongqin Zhang[1,2†], Cong Wang[1,2,3], and Wei Ji[1,2,3*]

*1 AI-Driven Quantum Materials Research Center, School of Physics, Renmin University of China, Beijing 100872, China*

[2]*School of Physics, Key Laboratory of Quantum State Construction and Manipulation (Ministry of Education), Renmin University of China, Beijing, 100872, China*

[3]*Xiongan Future Industrial Institute, Renmin University of China, Xiongan 071700, China*

† These authors contributed equally to this work. * *Emails: wji@ruc.edu.cn (W.J.)*

**ABSTRACT:** Atomic reconstruction in moiré superlattices reshapes interlayer coupling and electronic states, yet how inequivalent stacking registries govern structural relaxation remains unclear. Here, we combine a fine-tuned machine-learned interatomic potential with first-principles calculations to investigate twisted bilayer 1T-$PtSe_2$, whose three high-symmetry stackings have distinct energies ($AA<AC<AB$). As the twist angle decreases, AA domains expand initially at the expense of AB regions. Near 1.79°, the AC area fraction reaches a maximum and then subsequently decreases, marking a crossover in the reconstruction mechanism. This crossover involves increasing radial in-plane displacements around AC regions and pronounced threefold out-of-plane corrugation around AB and AC regions. A similar crossover occurs in twisted bilayer $PtS_2$ near 1.41°, consistent with differences in their mechanical properties and interlayer interactions. A generalized Frenkel–Kontorova model further reveals that the stacking-energy hierarchy primarily determines moiré domain morphology, whereas the characteristic angle reflects the competition between stacking-energy gains and material-dependent deformation costs. Reconstruction also tunes the band gap and gives rise to an emergent breathing kagome electronic lattice. These findings establish stacking-energy hierarchy as a guiding principle for moiré reconstruction, providing a foundation for engineering unconventional moiré electronic lattices and exploring the correlated and topological phases they may host.

# 1. Introduction

Structural relaxation is a key determinant of the electronic properties of moiré superlattices, which host a range of emergent quantum phases, including unconventional superconductivity, correlated insulating states, and quantum anomalous Hall states[1-6]. Their low-energy electronic structures are shaped not only by the geometric modulation generated by a small twist or lattice mismatch, but also by the spatially varying interlayer coupling associated with local stacking. Atomic relaxation reshapes this landscape by redistributing stacking domains, modifying interlayer separations, and introducing in-plane strain and [7-9]. These structural changes alter the moiré potential, electronic bandwidths, and real-space localization of low-energy states, thereby influencing the conditions under which correlated and topological phases emerge[5, 10-13]. Understanding how the atomic structure reconstructs is therefore essential to understanding and controlling the electronic states of moiré materials.

Moiré structural reconstruction is governed by the competition between interlayer stacking energies and the intralayer elastic cost of deformation. In widely studied near-0° parallel homobilayers of graphene[14], h-BN[15], and H-phase transition-metal dichalcogenides (TMDs)[16], the local stacking-energy landscape typically consists of two degenerate low-energy configurations (AB and BA) and a higher-energy AA configuration. Atomic relaxation therefore favors the formation of alternating triangular AB and BA domains separated by domain walls. However, this energetic degeneracy need not persist in materials with different crystal structures. In 1T-phase bilayers, for example, can exhibit three energetically inequivalent stacking configurations. How such inequivalence alters the resulting moiré patterns, and how the competing stacking regions accommodate structural relaxation, remain open questions.

Bilayer 1T-$PtSe_2$ provides a promising platform for investigating these questions. Monolayer $PtSe_2$ has been experimentally synthesized, while its environmental stability and pronounced layer-dependent electronic properties have attracted considerable interest[17]. Adjacent $PtSe_2$ layers exhibit strong interlayer coupling arising from hybridization between the $p_z$ orbitals of interfacial Se atoms, giving the interlayer bonding a quasi-covalent character[18]. The resulting bonding–antibonding splitting makes the band edges and band gap highly sensitive to local stacking registry and interlayer separation. Previous studies have identified moiré flat bands in twisted bilayer $PtSe_2$ and described its electronic structure near a twist angle of 6° in terms of an effective triangular lattice[19, 20]. Meanwhile, structural relaxation in TMD moiré bilayers can involve local rotations, dilation, and out-of-plane corrugation. However, how the competition among energetically inequivalent stacking configurations reshapes the atomic reconstruction in strongly coupled $PtSe_2$, and whether the resulting electronic states can develop localization patterns beyond a simple triangular lattice, remain unresolved.

Here, we combine a fine-tuned machine-learned interatomic potential with first-principles calculations to investigate the structural reconstruction and electronic properties of twisted bilayer $PtSe_2$. As the twist angle decreases, the energetically favorable AA domains initially expand at the expense of the high-energy AB regions. At smaller angles, the AC area fraction reaches a maximum and then decreases, marking a characteristic reconstruction angle of approximately 1.79°, below which further AA expansion increasingly occurs at the expense of the intermediate-energy AC regions. This crossover is accompanied by an increasing radial component of the in-plane displacement around AC regions and pronounced threefold out-of-plane corrugation around AB and AC regions. A comparison with twisted bilayer $PtS_2$ reveals a similar crossover at a smaller angle of approximately 1.41°, consistent with differences in their elastic properties and stacking energetics. To gain a more general understanding of moiré reconstruction, we further employ a generalized Frenkel–Kontorova model to disentangle the roles of stacking energetics and mechanical properties. The model reveals that the stacking-energy hierarchy primarily determines the domain morphology, whereas the competition between stacking-energy gains and material-dependent deformation costs governs the characteristic reconstruction behavior. The reconstructed $PtSe_2$ superlattices also exhibit a tunable band gap and distinct electronic localization patterns, including triangular and ring-like states and an emergent breathing kagome electronic lattice. Together, these results establish how a three-level stacking-energy hierarchy can select distinct reconstruction regimes and organize emergent moiré electronic states.

# 2. Results and discussion

## 2.1 Relative energies and electronic structures of local stacking configurations

The local stacking registry plays a key role in determining the structural stability and electronic properties of bilayer $PtSe_2$. Figure 1(a) illustrates three high-symmetry stacking configurations of bilayer 1T-$PtSe_2$, namely AA, AB, and AC. In AA stacking, Pt atoms in the two layers are vertically aligned. In AB and AC stackings, the upper-layer Pt atoms align with the outer and interfacial Se atoms of the lower layer, respectively. Figure 1(b) compares the relative stacking energies of bilayer $PtSe^2$ with those of graphene, h-BN, and H-phase TMDs, including $MoS_2$, $MoTe_2$, and $WSe_2$. In these reference systems, near a twist angle of 0°, there are two energetically degenerate low-energy stackings, AB, and BA, while AA is energetically unfavorable. Consequently, atomic relaxation at small twist angles generally favors the formation of triangular AB and BA domains separated by domain walls[15, 16, 21, 22]. In contrast, bilayer 1T-$PtSe_2$ exhibits three energetically inequivalent stacking configurations, with AA being the most stable, AB being the least favorable, and AC lying in between [Fig. 1(b)]. This energy hierarchy favors the preferential expansion of AA domains, in contrast to the concurrent growth of two degenerate low-energy domains in conventional moiré bilayers. The relatively small energy difference between AA and AC further suggests that AC regions may accommodate structural reconstruction differently from the high-energy AB regions.

The stacking dependence is also reflected in the electronic structures of bilayer $PtSe_2$. Figure 1(c) shows the atom-projected band structure of AA-stacked bilayer $PtSe_2$, while those of AB and AC stackings are presented in Fig. S2. All three configurations exhibit indirect band gaps of 0.65, 1.18, and 0.96 eV for AA, AB, and AC, respectively. The projected band structures reveal substantial contributions from the $p_z$ orbitals of Se atoms near the valence-band edges, while both the $d$ orbitals of Pt atoms and $p$ orbitals of Se atoms contribute to the conduction bands [Fig. S2(a-f)]. The smaller band gap of AA stacking is consistent with stronger interlayer orbital hybridization associated with its reduced interlayer spacing [Fig. S2(g)]. In twisted bilayer $PtSe_2$, these stacking configurations coexist within the moiré supercell, where their distinct energetics and electronic structures influence both atomic reconstruction and the resulting electronic states.

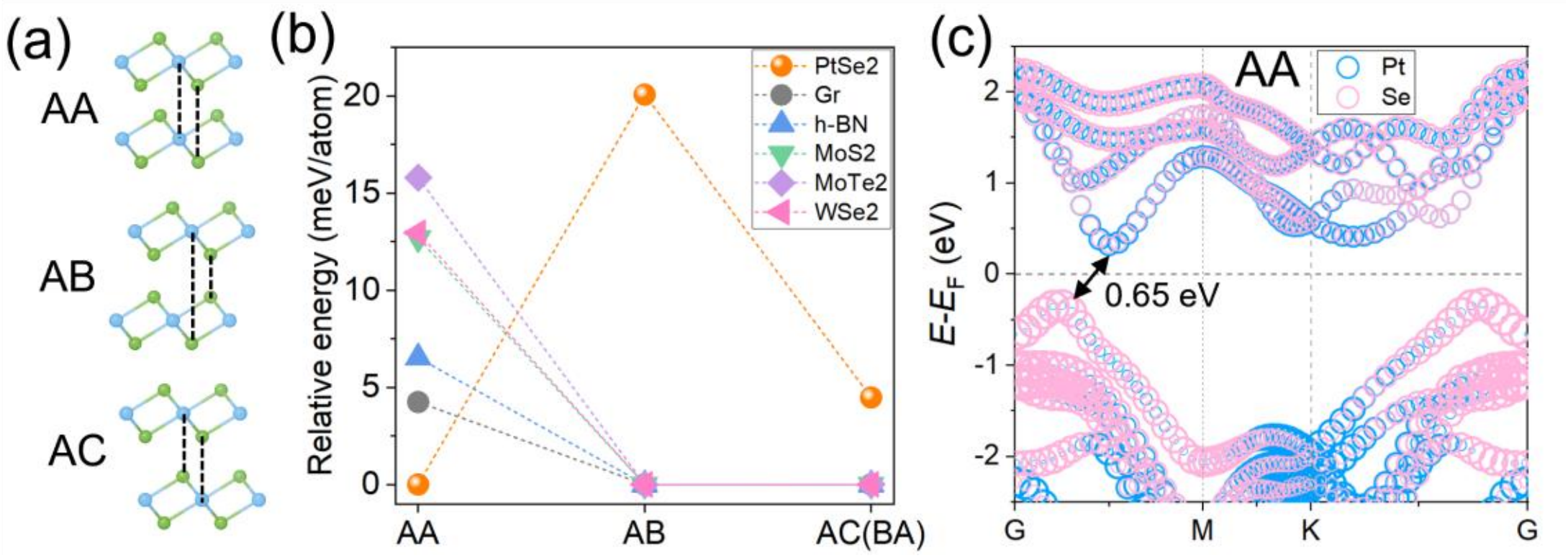

Fig. 1. Relative stacking energies and electronic structure of bilayer $PtSe_2$. (a) Side views of the three high-symmetry stacking configurations (AA, AB, and AC) of bilayer 1T-$PtSe_2$. (b) Relative stacking energies of bilayer $PtSe_2$, graphene, h-BN, 2H-$MoS_2$, 2H-$MoTe_2$, and 2H-$WSe_2$ in three high-symmetry stacking configurations. For each material, the energies are referenced to its lowest-energy stacking configuration and normalized by the number of atoms. (c) Atom-projected electronic band structure of AA-stacked bilayer $PtSe_2$. Blue and pink circles represent contributions from Pt and Se atoms, respectively.

## 2.2 Twist-angle-dependent structural reconstruction

To determine how these local stacking preferences are accommodated in a twisted bilayer, the moiré superlattices were relaxed using the fine-tuned Orb-v3 machine-learned interatomic potential. Figures 2(a–c) show the interlayer-spacing distributions of relaxed twisted bilayer $PtSe_2$ at 3.89°, 1.79°, and 1.08°, respectively. As the twist angle decreases, the structural reconstruction becomes increasingly pronounced, with the energetically favorable AA regions expanding at the expense of the higher-energy AB regions, accompanied by substantial out-of-plane corrugation (see Fig. S3 for the corresponding atomic structures). At 3.89°, the AA regions form compact, nearly circular domains, as outlined by the red dotted line in Fig. 2(a). In this state, the areas of the various stacking regions are comparable, closely resembling a rigid moiré structure. As the twist angle decreases to 1.79°, the AA and AC domains expand into approximately triangular shapes, accompanied by a pronounced contraction of the AB regions [Fig. 2(b)], like other common moiré patterns. At 1.08°, the AA domains further develop into rounded hexagonal shapes, while the AB regions become increasingly confined [Fig. 2(c)], and the AC regions are simultaneously compressed. Interestingly, unlike the alternating triangular domains commonly observed in near-0° parallel moiré bilayers, this hexagonal domain pattern resembles that found in near-60° antiparallel TMD bilayers[23]. The progressive evolution of the moiré pattern with twist angle originates from the energetic competition among the three energetically inequivalent stacking registries [Figs. 1(b) and S4].

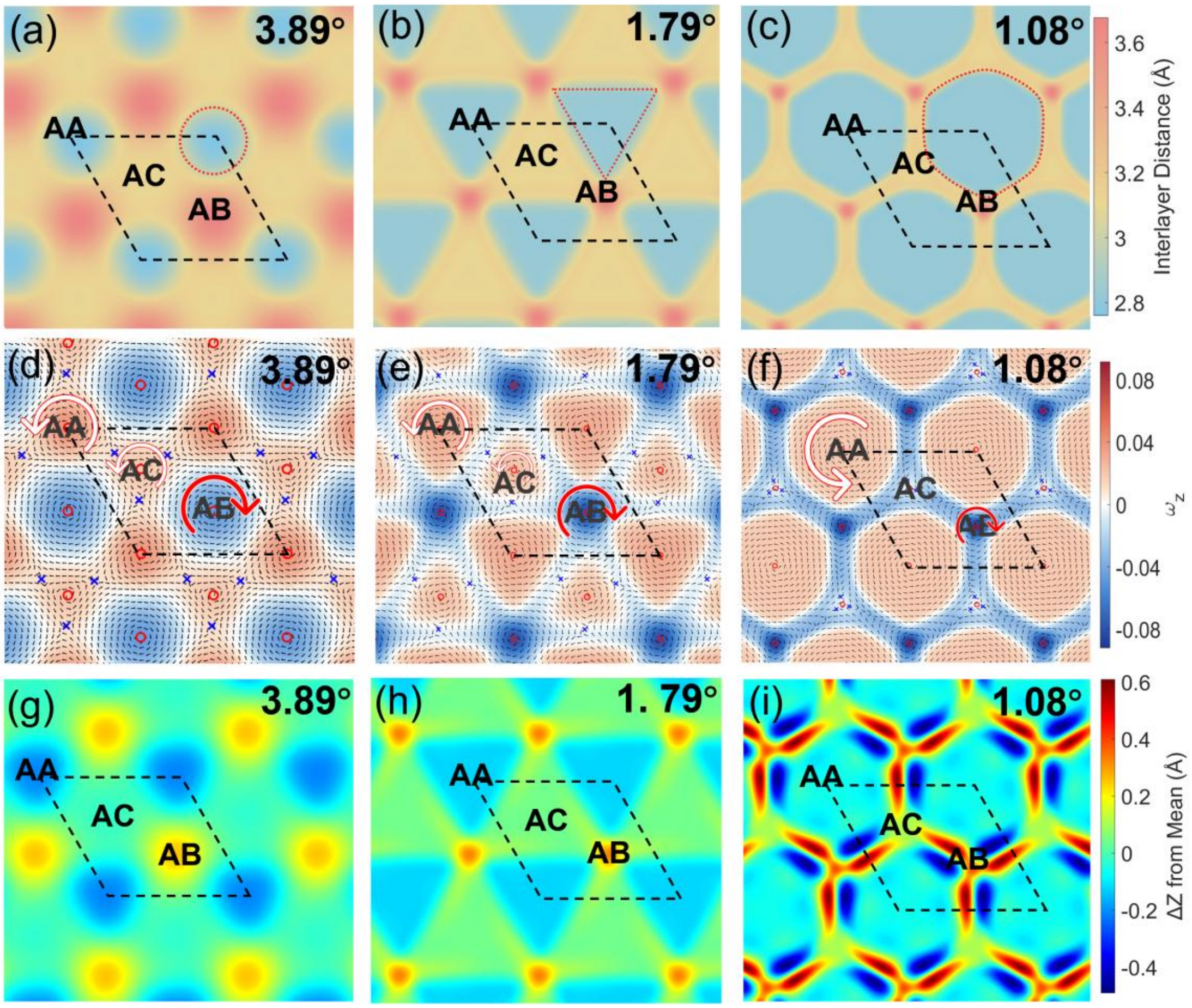

Fig. 2. Twist-angle-dependent structural reconstruction of twisted bilayer $PtSe_2$. (a–c) Interlayer-spacing distributions of the relaxed structures at twist angles of 3.89°, 1.79°, and 1.08°, respectively. Red dotted lines highlight the evolution of the AA domains from nearly circular to triangular and rounded hexagonal shapes. (d–f) Corresponding in-plane displacement fields of the upper interfacial Se atoms (black arrows), with the background colors representing the local displacement curl ($\omega_z$). Red and blue regions indicate positive and negative, respectively. Red open circles mark the vortex centers, while blue crosses denote saddle points of the in-plane displacement field. Curved arrows indicate the representative vortex circulation directions. (g–i) Spatial distributions of the out-of-plane height variations ($\Delta Z$) of the upper interfacial Se atoms relative to their mean height. Black dashed parallelograms outline the moiré supercells, with representative AA, AB, and AC stacking regions labeled.

The expansion of AA domains and contraction of AB regions are accompanied by a pronounced evolution of the in-plane displacement field. Figures 2(d–f) show the in-plane displacement vectors of the upper interfacial Se atoms, together with the corresponding local displacement curl $\omega_z$. At 3.89°, the displacement fields around the AA and AC regions exhibit counterclockwise vortex-like patterns, opposite to the clockwise rotations around the AB regions [Fig. 2(d)]. As the twist angle decreases to 1.79° [Fig. 2(e)], the AA-centered vortices expand, whereas those around the AB regions gradually contract. The AA and AB regions retain well-defined, predominantly azimuthal displacement patterns throughout this evolution. At 1.08° [Fig. 2(f)], the AA-centered vortices further expand and the AB-centered vortices become more confined, while the shrinking AC regions develop a mixed radial–azimuthal displacement pattern. These distinct displacement patterns indicate that the three stacking regions accommodate structural reconstruction through different in-plane relaxation modes. Figures 2(g–i) show the height variations $\Delta Z$ of the upper interfacial Se atoms relative to their mean height, further revealing the out-of-plane reconstruction driven by the energetic inequivalence of the three stacking configurations. At 3.89°, the height distribution exhibits smooth, nearly axisymmetric profiles around the high-symmetry stacking regions, with a height minimum around AA and a maximum near AB [Fig. 2(g)]. As the twist angle decreases to 1.79°, a threefold modulation begins to develop around the AB regions [Fig. 2(h)]. At 1.08°, the three-lobed corrugation becomes more pronounced, with the highest peaks and deepest troughs concentrated along the boundaries between neighboring stacking domains [Fig. 2(i)]. The evolution from nearly axisymmetric height profiles to localized three-lobed corrugation, together with the changes in the in-plane displacement field, reveals distinct relaxation modes at different twist angles. The lower interfacial Se atoms exhibit approximately opposite in-plane rotational patterns and out-of-plane corrugation compared with the upper interfacial Se atoms, as shown in Fig. S5.

## 2.3 Characteristic angles of structural reconstruction

To further quantify the structural reconstruction, we examine the twist-angle dependence of stacking-domain areas, atomic displacements, and in-plane and out-of-plane deformation modes in twisted bilayer $PtSe_2$ (see Section S2 for details). Figure 3(a) shows the area proportions of the AA, AB, and AC stacking regions, together with the proportions of all other regions. As the twist angle decreases, the proportion of AA continues to increases, accompanied by a reduction in the AB and others-region fractions. Notably, near 1.79°, the AC area fraction reaches a maximum and begins to decrease sharply, while AA expansion accelerates, as highlighted by the green and blue shading in Fig. 3(a). With the high-energy AB regions already strongly confined, further AA expansion occurs increasingly at the expense of the intermediate-energy AC regions, marking a shift in the redistribution of stacking domains below 1.79°. Figure 3(b) shows the maximum and minimum in-plane displacements of the interfacial Se atoms, together with the range of out-of-plane corrugation. The maximum in-plane displacement increases continuously with decreasing twist angle, while the out-of-plane corrugation remains nearly constant at larger angles before increasing sharply below 1.79°.

These changes indicate a characteristic crossover in moiré reconstruction near 1.79°, beyond the simple expansion of energetically favorable stacking domains at the expense of unfavorable ones.

We further examine the azimuthal displacement fraction $C_{tan}$ to clarify this change, as shown in Fig. 3(c). The AA and AB regions maintain predominantly azimuthal displacement patterns, with $C_{tan}$ close to 1. In contrast, $C_{tan}$ in the AC regions decreases sharply below 1.79°, reaching approximately 0.5 at 1.08°. This reduction indicates an increasing radial component of the displacement field, consistent with the mixed radial–azimuthal relaxation pattern observed in Fig. 2(f). Meanwhile, the third-order angular Fourier amplitude $a_3(h)$, which characterizes the threefold modulation of the out-of-plane height profile, increases markedly around the AB and AC regions when the angle is less than 1.79° [Fig. 3(d)]. These changes point to a shift in the dominant relaxation mechanism near 1.79°. At larger twist angles, azimuthal in-plane displacements favor AA expansion primarily through the contraction of high-energy AB regions. Once the AB regions become strongly confined, further AA expansion can no longer be accommodated mainly through this pathway. Instead, radial displacements around AC regions and C3-symmetric out-of-plane corrugation provide additional relaxation channels, allowing further AA expansion at the expense of the intermediate-energy AC regions while accommodating the associated elastic deformation. This change in the relaxation mechanism explains the reversal of the AC area-fraction trend in Fig. 3(a) and identifies a characteristic reconstruction angle (1.79°) in twisted bilayer $PtSe_2$.

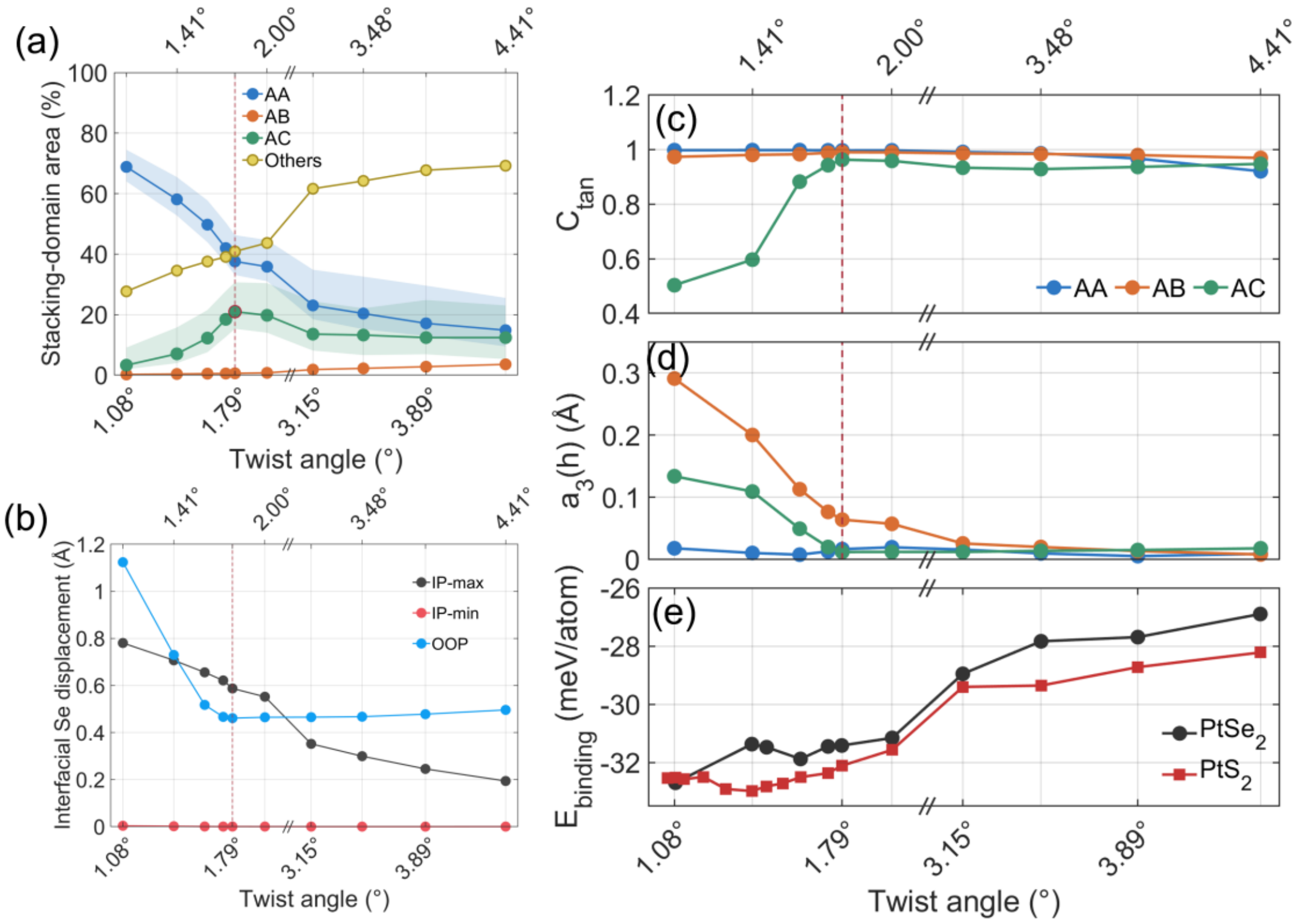

Fig. 3. Twist-angle-dependent structural reconstruction of twisted bilayer $PtSe_2$. (a) Area fractions of AA, AB, AC, and other stacking regions in twisted bilayer $PtSe_2$. The blue and green shaded regions highlight the changes in AA and AC area fractions, respectively. (b) Maximum and minimum in-plane displacements of the interfacial Se atoms (IP-max and IP-min) and out-of-plane corrugation (OOP). (c) Azimuthal displacement fraction $C_{tan}$ in the three stacking regions. (d) Third-order angular Fourier amplitude $a_3(h)$ of the out-of-plane height profiles. The dashed vertical lines indicate the characteristic reconstruction angle of $PtSe_2$ (1.79°). (e) Interlayer binding energies of relaxed twisted bilayer $PtSe_2$ and $PtS_2$ as functions of twist angle.

To examine the material dependence of this reconstruction behavior, we performed a similar structural analysis for twisted bilayer $PtS_2$. Twisted bilayer $PtS_2$ exhibits comparable changes in stacking-domain areas and relaxation modes, but with a smaller characteristic reconstruction angle of approximately 1.41° (Fig. S6). Figure 3(e) compares the twist-angle-dependent binding energies of $PtSe_2$ and $PtS_2$. Although the binding energies generally become more negative with decreasing twist angle, both curves exhibit subtle zigzag-like variations near their respective characteristic angles. These local deviations from the overall energy trend coincide with changes in the structural relaxation modes, suggesting an energetic signature of the crossover from predominantly in-plane relaxation to coupled in-plane and out-of-plane deformation. The different characteristic angles can be further understood from the mechanical properties and interlayer stacking energetics of the two materials. As summarized in Table S1, the in-plane elastic constants $C_{11}$ and $C_{66}$ of monolayer $PtSe_2$ are 80.85 and 29.98 N/m, respectively, lower than those of $PtS_2$ (93.92 and 35.74 N/m). The bending rigidity κ of $PtSe_2$ is also smaller than that of $PtS_2$ (4.89 versus 5.27 eV). Meanwhile, the AA–AB binding-energy difference is slightly larger in $PtSe_2$ (0.121 eV) than in $PtS_2$ (0.113 eV), as listed in Table S2. The lower mechanical stiffness and larger stacking-energy contrast in $PtSe_2$ favor structural deformation at a relatively larger twist angle.

To extend our understanding of moiré reconstruction to a broader class of two-dimensional materials, we employ a generalized Frenkel–Kontorova model (see Section S3). Base the stacking-energy hierarchy of $PtSe_2$, the model reproduces the sequential contraction of AB and AC regions with decreasing twist angle, consistent with the domain redistribution observed in Fig. 3(a). Introducing energetic degeneracy between AA and AC yields alternating triangular domains [Fig. S7(f)], resembling the characteristic moiré patterns observed in near-0° graphene and H-phase TMD bilayers. In contrast, increasing the energetic preference for AA stacking leads to extended hexagonal AA domains separated by narrow domain walls [Fig. S7(c)]. At a twist angle of 1°, the AA area fraction varies from 49.4% to 93.1% across the four stacking-energy hierarchies examined. For a given stacking-energy hierarchy, however, varying either $\kappa$ or interlayer normal force constant $K_{\perp}$ over the ranges examined changes the AA area fraction by less than 0.5 percentage points, with the overall domain morphology remaining largely unchanged (Figs. S8 and S9). These model results identify the relative energies of local stacking configurations as the primary factor governing moiré domain morphology, while the mechanical properties of the constituent materials contribute to determining the characteristic reconstruction angle. This physical picture extends beyond $PtSe_2$ and $PtS_2$ and provides a framework for understanding structural reconstruction in other moiré bilayers with different stacking-energy landscapes.

## 2.4 Electronic structures and emergent kagome states

The angle-dependent structural reconstruction further reshapes the electronic states of twisted bilayer $PtSe_2$. Figures 4(a, b) show the electronic band structures and corresponding densities of states (DOS) at twist angles of 3.15° and 1.79°, respectively. Numerous nearly flat bands emerge near the Fermi level, with their number increasing as the twist angle decreases. By examining the real-space wavefunction norm squares $|\varphi|^2$ of these emergent states at the G-point, we identify three distinct types of electronic localization, highlighted in orange, pink, and blue. First, the conduction-band states exhibit triangular localization within the AA domains [Figs. 4(c)], where strong interlayer bonding interactions lower their energies [Figs. 4(d)]. This triangular localization persists at 1.79°, with its spatial profile adapting to the expansion and reconstruction of the AA domains [Figs. S10(c, d)]. Second, the valence-band states are strongly confined to the centers of AA domains and exhibit broken rotational symmetry [Figs. 4(g) and S10(a)]. Their interlayer antibonding interactions raise the valence-band energies, contributing to the reduction of the band gap [Figs. 4(h)]. While these two types of electronic states retain their characteristic localization patterns upon structural reconstruction, the blue-highlighted states exhibit a more pronounced evolution in their spatial arrangement. At 3.15° the blue-highlighted electronic states form triangular ring-like distributions surrounding the AA regions [Figs. 4(e, f)]. As the twist angle decreases, the increasing moiré period enlarges the separation between localized electronic states and reduces their spatial overlap. At 1.79°, these states develop a trimerized localization pattern, forming a breathing kagome electronic lattice [Figs. 4(i, j)]. Furthermore, the emergent kagome electronic states is closely associated with the out-of-plane structural distortion, with electronic states preferentially confined to corresponding sites within the moiré superlattice.

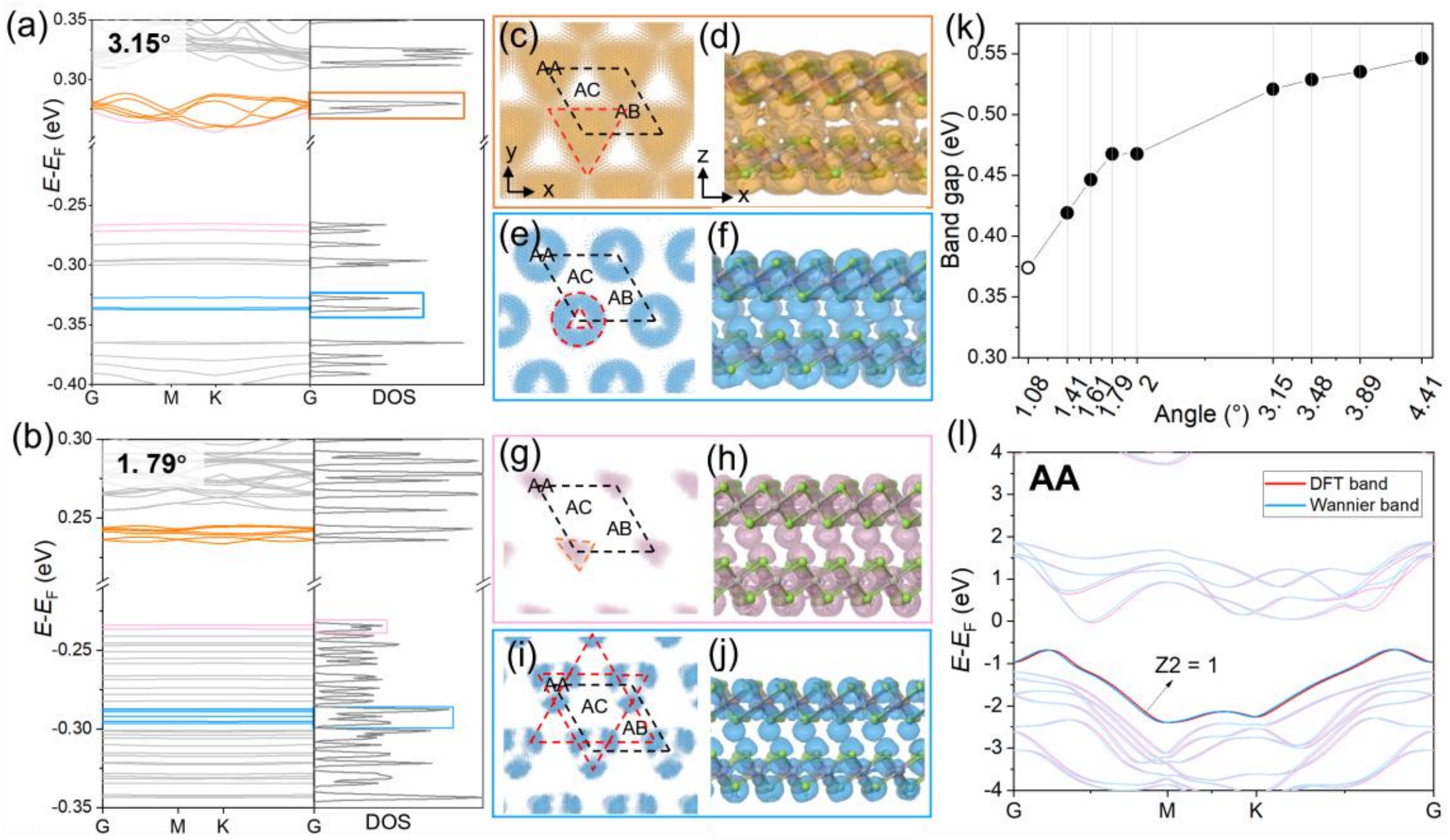

Fig. 4. Emergent moiré electronic states and band topology in twisted bilayer $PtSe_2$. (a, b) Electronic band structures and corresponding densities of states (DOS) of twisted bilayer $PtSe_2$ at twist angles of 3.15° and 1.79°, respectively. Orange, pink, and blue highlights indicate three types of electronic states near the Fermi level. (c, d) Top and side views of the real-space distributions of $|\varphi|^2$ for the orange-highlighted bands in (a). (e, f) The $|\varphi|^2$ for the blue-highlighted bands in (a). (g, h) The $|\varphi|^2$ for the pink-highlighted bands in (b). (i, j) The $|\varphi|^2$ for the blue-highlighted bands in (b). Black dashed parallelograms outline the moiré supercells, with representative AA, AB, and AC regions labeled. Red dashed triangles highlight the characteristic electronic localization patterns. The isosurface value of the wavefunctions are $2\times10^{-4}$ e/Å$^3$. (k) Twist-angle dependence of the calculated band gap, with the open circle at 1.08° indicating an extrapolated value. (l) Comparison of the DFT and Wannier-interpolated band structures of AA-stacked

bilayer $PtSe_2$, with the nontrivial ($Z_2$) invariant indicated.

The influence of structural reconstruction on interlayer electronic coupling is further reflected in the twist-angle-dependent band gap [Fig. 4(k)]. The calculated band gap decreases from 0.54 eV at 4.41° to 0.42 eV at 1.41°, with an extrapolated value of 0.37 eV at 1.08°. As discussed in Fig. 1, AA stacking exhibits the smallest interlayer separation and band gap among the three high-symmetry configurations. The reduced interlayer spacing enhances the hybridization of interfacial Se ($p_z$) orbitals through covalent-like quasi-bonding, resulting in pronounced bonding–antibonding splitting[18]. In particular, the upward shift of antibonding valence states contributes to the band-gap reduction. Therefore, the increasing proportion of AA and the resulting strong interlayer hybridization, due to the accompanying reduction in interlayer spacing are consistent with the band-gap narrowing. Figure 4(l) compares the DFT and Wannier-interpolated band structures of AA-stacked bilayer $PtSe_2$, showing good agreement between them. The indicated valence-band manifold carries a nontrivial ($Z_2$) invariant of 1. Given that the flat bands exhibit kagome electronic lattice around the AA regions, their connection to the nontrivial AA parent bands suggests the possibility of realizing topological moiré flat bands. The combination of flat-band localization, strong interlayer coupling, and nontrivial parent-band topology offers opportunities to explore correlated electronic states and potentially quantum spin Hall insulating phases under suitable hole doping.

Together, these results identify a registry-dependent reconstruction, which arises from competition among three energetically unequal stacking configurations. Below the characteristic angle, the increasing radial component of AC-centered displacements and the enhanced threefold corrugation around AB and AC indicate a redistribution of in-plane and out-of-plane relaxation among competing stacking regions. The distinct characteristic angles in $PtSe_2$ and $PtS_2$ are consistent with differences in their elastic stiffnesses and interlayer stacking energetics, reflecting the balance between stacking-energy gains and deformation costs. In twisted bilayer $PtSe_2$, the reconstructed interlayer geometry and modified orbital hybridization give rise to distinct interfacial electronic states, exhibiting triangular and ring-like localization patterns as well as an emergent breathing kagome-like electronic lattice.

# Conclusion

In summary, we combined a fine-tuned machine-learning interatomic potential with first-principles calculations to investigate structural reconstruction and its electronic consequences in twisted bilayer $PtSe_2$. Unlike conventional near-0° moiré bilayers with two degenerate low-energy stackings, bilayer 1T-$PtSe_2$ exhibits three energetically inequivalent stacking configurations (AA<AC<AB). This stacking-energy hierarchy gives rise to two reconstruction regimes separated by a material-dependent characteristic angle: reconstruction primarily contracts AB domains above this angle and AC domains below it. As the twist angle decreases across this crossover, relaxation shifts from predominantly in-plane azimuthal displacements to coupled radial and out-of-plane deformations, accompanied by pronounced threefold-symmetric corrugation. The characteristic reconstruction angle is approximately 1.79° for $PtSe_2$, compared with 1.41° for $PtS_2$, consistent with differences in their mechanical properties and interlayer stacking interactions. Furthermore, the generalized Frenkel–Kontorova model reveals that the stacking-energy hierarchy primarily determines the moiré domain morphology, whereas the characteristic reconstruction angle is governed by the competition between stacking-energy gains and material-dependent deformation costs. This distinction provides a general framework for understanding the structural reconstruction of moiré bilayers with different stacking-energy landscapes and mechanical properties. Reconstruction also modulates the band gap and reorganizes the interfacial electronic states, giving rise to triangular and ring-shaped localized states as well as a breathing kagome electronic lattice. The emergent kagome-like flat bands may be topologically nontrivial, potentially supporting a quantum spin Hall insulating state under suitable hole doping. These findings establish a link between stacking-energy inequivalence, atomic reconstruction, and the spatial organization of moiré electronic states. This framework extends to other T-phase materials and, more broadly, to two-dimensional systems with inequivalent stackings, offering a basis for engineering moiré electronic lattices and exploring topological phases through material selection and twist-angle control.

## Computational methods

**DFT calculations for $PtSe_2$.** First-principles calculations were performed using the Vienna *ab initio* Simulation Package (VASP) with the projector augmented-wave (PAW) method[24, 25]. The exchange–correlation interactions were described using the $r^2$SCAN meta-generalized gradient approximation, supplemented by Grimme's D3 dispersion correction with Becke–Johnson damping. A plane-wave energy cutoff of 600 eV and a Γ-centered $13 \times 13 \times 1$ $k$-point mesh were adopted for the primitive-cell calculations of $PtSe_2$. The energy convergence criterion was set to $10^{-6}$ eV, and the atomic structures were relaxed until the residual forces were below 0.005 eV/Å. For the topology calculations, spin–orbit coupling was included self-consistently for the untwisted AA-stacked $PtSe_2$ bilayer at fixed geometry. A spinor Hamiltonian was constructed with Wannier90 using Pt *s* and *d* and Se *s* and *p* orbital projections. The two-dimensional $Z_2$ invariant was determined with WannierTools from the Wilson-loop evolution of the 44 occupied spinor bands on the $k_z = 0$ plane.

To enable structural relaxation of large-scale twisted bilayer $PtSe_2$, a $PtSe_2$-specific reference dataset was constructed from *ab initio* molecular dynamics (AIMD) simulations performed using VASP. The dataset comprised approximately 7,800 atomic configurations sampled from bilayer $PtSe_2$ with different stacking registries. All configurations were modeled using $4 \times 4$ supercells, and the corresponding DFT energies, atomic forces, and stresses were collected as reference data (See Section S1 for details).

**Machine-learned interatomic potential.** The pretrained Orb-v3-conservative-inf-omat machine-learned interatomic potential was fine-tuned using the DFT reference dataset, which was randomly divided into training (80%), validation (10%), and test (10%) subsets[26]. The model was optimized using a weighted loss function incorporating energy, force, and stress contributions, and the checkpoint with the lowest validation loss was selected for subsequent calculations. All twisted bilayer $PtSe_2$ structures were then relaxed using the fine-tuned Orb-v3 potential with the fast inertial relaxation engine (FIRE) algorithm, while keeping the supercell lattice vectors fixed. Structural relaxation was considered converged when the maximum residual atomic force was below 0.01 eV $Å^{-1}$ and the total-energy change between consecutive optimization steps was less than $10^{-4}$ eV. The fine-tuned Orb potential was also used to calculate the mechanical properties of the untwisted $PtSe_2$ and $PtS_2$ monolayers and bilayers, including the in-plane elastic constants, monolayer bending rigidities, and registry-dependent interlayer normal force constants (Tables S1 and S2).

**Electronic structure of twisted $PtSe_2$.** The electronic structures of the relaxed small-angle twisted bilayer $PtSe_2$ were further calculated using the real-space electronic structure package RESCU[27]. The Perdew–Burke–Ernzerhof (PBE) exchange–correlation functional within the generalized gradient approximation (GGA) was employed, together with the linear combination of atomic orbitals (LCAO) method using a double-zeta polarized (DZP) basis set. The real-space mesh resolution was set to 0.4 Bohr. The convergence criteria for the energy and charge density variations per valence electron were set to $1.0 \times 10^{-5}$ Hartree and $1.0 \times 10^{-5}$ electrons, respectively. The Brillouin zone was sampled using a $1 \times 1 \times 1$ *k*-point mesh. A vacuum layer over 16 Å in thickness was adopted for all structures to eliminate interactions among image layers.

# Acknowledgment

We gratefully acknowledge the financial support from the Ministry of Science and Technology (MOST) of China (Grant No. 2023YFA1406500), the National Natural Science Foundation of China (Grants No. 52461160327, No. 92477205, and No. 12674248). C.W. discloses support for the research of this work from the Young Elite Scientists Sponsorship Program of the Beijing High Innovation Plan (No. 20250666) and the Fundamental Research Funds for the Central Universities, and the Research Funds of Renmin University of China (No. 24XNKJ17). Z.L. was supported by the Outstanding Innovative Talents Cultivation Funded Programs 2025 of Renmin University of China.